\documentclass[conference]{IEEEtran}
\usepackage{fancyhdr}
\IEEEoverridecommandlockouts

\usepackage{booktabs}
\usepackage{tagging}
\usepackage{sc26repro}

\usepackage{float}
\usepackage{enumitem}
\usepackage{xspace}
\usepackage{cite}
\usepackage{amsmath,amssymb,amsfonts}
\usepackage{siunitx}
\usepackage{algorithm}
\usepackage{algorithmicx}
\usepackage{algpseudocode}
\usepackage{graphicx}
\usepackage{textcomp}
\usepackage{xcolor}
\usepackage{url}
\def\BibTeX{{\rm B\kern-.05em{\sc i\kern-.025em b}\kern-.08em
    T\kern-.1667em\lower.7ex\hbox{E}\kern-.125emX}}

\usepackage{xcolor}
\definecolor{darkblue}{rgb}{0.0, 0.0, 0.55}

\newcommand{\alg}{TriBIT\xspace}

\newcommand{\link}[1]{\textit{\textcolor{black}{#1}}}

\begin{document}

\title{\alg: Triangle Counting Using \\ Binary Tensor Core Operations}


\author{\IEEEauthorblockN{Sixte Oriol Llenas Segura}
\IEEEauthorblockA{\textit{Barcelona Supercomputing Center} \\
\textit{Universitat Politècnica de Catalunya}\\
sixte.llenas@bsc.es}
\and
\IEEEauthorblockN{Marc Casas}
\IEEEauthorblockA{\textit{Barcelona Supercomputing Center} \\
\textit{Universitat Politècnica de Catalunya}\\
marc.casas@bsc.es}
}
\IEEEaftertitletext{\vspace{-4mm}}

\maketitle
\pagenumbering{gobble}

\thispagestyle{fancy}
\lhead{}
\rhead{}
\chead{}
\lfoot{\footnotesize{
SC26, November 15-20, 2026, Chicago, Illinois, USA
\newline 979-8-3195-4789-7/26/\$31.00 \copyright 2026 IEEE}}
\rfoot{}
\cfoot{}
\renewcommand{\headrulewidth}{0pt}
\renewcommand{\footrulewidth}{0pt}

\begin{abstract}
The graph Triangle Counting (TC) problem appears frequently in scientific computing domains such as large-scale graph processing, bioinformatics or social network analysis, motivating the need for efficient TC techniques on HPC platforms. However, existing approaches deliver suboptimal end-to-end performance due to 
(i) high memory consumption;
(ii) expensive graph preprocessing overheads; and
(iii) substantial data movement across heterogeneous CPU-GPU platforms.

To overcome these problems, we propose \alg, the first TC algorithm for GPUs that (1) leverages bitmap-based compressed data structures particularly tailored to the TC problem, significantly reducing memory footprint; and (2) exploits bitwise operations in GPU Tensor Core Units (TCUs).
On single-GPU scenarios, using 810 sparse graphs from the SuiteSparse Matrix Collection, \alg achieves geometric mean speedups ranging from $4.63\times$ to $213.61\times$ over state-of-the-art approaches. 
In multi-GPU scenarios, \alg processes graphs with more than 128 billion edges, achieving a throughput of 381 billion triangles per second on 32 GPUs\footnote{Code is available at \link{https://github.com/sixt99/TriBIT/tree/main}.}.



\end{abstract}

\section{Introduction}
The graph Triangle Counting (TC) problem \cite{triangle_hasan_2018} appears frequently in scientific computing domains such as large-scale graph processing, where TC is used for spam detection or link recommendation \cite{10.1145/1401890.1401898}; bioinformatics, where TC makes it possible to identify densely connected clusters that indicate biological significance in protein-protein interaction networks \cite{Andreopoulos2009}; or social network analysis, where TC is extensively used to detect communities or analyze social cohesion \cite{10.1145/2775108}. 
Unlike many graph algorithms such as breadth-first search (BFS) \cite{10.1145/3710848.3710859, elbek2025blestblazinglyefficientbfs}, which process the same graph multiple times with different inputs or queries and thus amortize the preprocessing cost, TC is typically executed only once per graph. 
Thus, preprocessing is as important as the TC computation itself.

The increasing relevance of the TC problem in scientific computing has motivated the need for techniques able to efficiently run TC \cite{triangle_hasan_2018,efficient_becchetti_2010,colorful_pagh_2012,parallel_azad_2015,fast_wolf_2017,exact_makkar_2017,fast_bader_2023,comparative_wang_2018,optimal_jayaram_2021}, particularly on GPUs \cite{Green2014FastTC, gpu_green_2012, 8665796_2018, Pandey_2021, yasar2020blockbasedtrianglecountingalgorithm, 11153046, 2025-SCBV}.
Among these GPU-based approaches, ToT \cite{11153046} and WeTriC \cite{2025-SCBV} are the most recent proposals and 
deliver larger performance than earlier approaches. ToT is the first approach able to run TC on  GPU Tensor Core Units (TCUs) \cite{DBLP:journals/corr/abs-1803-04014} rather than CUDA cores by conceiving the TC problem as a sequence of sparse matrix operations.
WeTriC \cite{2025-SCBV} maps the graph wedges\footnote{A wedge in an undirected graph is a path consisting of exactly two edges that share a common central vertex.} to threads using an array that keeps track of per-vertex wedge counts.
Besides WeTriC and ToT, bbTC \cite{yasar2020blockbasedtrianglecountingalgorithm} is a remarkable technique that decomposes the TC problem into fine-grained, independent tasks that run asynchronously on both multi-core CPU and GPU devices, leveraging all the resources available in heterogeneous architectures.
However, although WeTriC, ToT, and bbTC are remarkable approaches, they leave performance on the table. Our experimental campaign indicates that they incur large memory consumption, expensive graph preprocessing, and significant data movement costs.


To overcome these problems, we propose the \alg algorithm. \alg is the first TC algorithm for GPUs that (1) leverages compressed data structures particularly tailored to the TC problem by representing the graph adjacency matrix in terms of bitmaps, which significantly reduces the \alg memory footprint; and (2) exploits the support of GPU Tensor Core Units (TCUs) for bitwise operations \cite{DBLP:journals/corr/abs-1803-04014, nvidia-ptx-70}.
While bitwise operations have been leveraged to accelerate tasks such as BFS \cite{10.1145/3710848.3710859, elbek2025blestblazinglyefficientbfs} or binarized neural networks \cite{DBLP:journals/corr/abs-2006-16578}, \alg is the first approach exploiting the potential of bitwise TCUs for accelerating TC.
The \alg algorithm is composed of two main components: the \textit{preprocessing}, which builds the data structures representing the graph adjacency matrix in terms of bitmaps, and the \textit{kernel}, which counts the triangles within the graph by analyzing its adjacency matrix. Both components run on GPU devices and incur low memory overhead. 

This paper makes the following contributions:
\begin{itemize}
    \item It proposes novel data structures that minimize memory consumption by eliminating a large portion of the empty segments in the adjacency matrix, and by leveraging bitmaps to represent the non-empty segments.
    \item It proposes the novel \alg algorithm. \alg is composed of two parts: (i) the \textit{preprocessing}, which transforms a standard representation of the adjacency sparse matrix to the \alg data formats; and (ii) the \textit{kernel}, which leverages bitwise operations supported by TCUs. 
    \item It evaluates \alg on single- and multi-GPU scenarios considering a wide set of 810 graphs with sparse adjacency matrices from the SuiteSparse Matrix Collection \cite{10.1145/2049662.2049663}. In the single-GPU scenario, \alg obtains geometric mean speedups of $7.17\times$, $213.61\times$, and $4.63\times$ over ToT \cite{11153046}, bbTC \cite{yasar2020blockbasedtrianglecountingalgorithm}, and WeTriC \cite{2025-SCBV}, respectively, which are the most relevant state-of-the-art approaches. 
    In multi-GPU scenarios, \alg successfully processes graphs of more than 128 billion edges, achieving a throughput of 381 billion triangles per second.    
\end{itemize}

\section{Background and Motivation}

\subsection{The Triangle Counting (TC) Problem}
\label{sec:trianglecounting}
The TC problem \cite{triangle_hasan_2018} involves determining the total number of triangles within a graph. Typically, a graph is defined as a structure consisting of a set of vertices $V$ (also called nodes) together with a set of edges $E$ that connect certain pairs of vertices. 
A graph is commonly represented by its adjacency matrix, $A\in\{0,1\}^{N\times N}$, where $a_{ij} = 1$ if node $i$ and node $j$ are connected, and $a_{ij} = 0$ otherwise. 
If the graph is \textit{undirected}, $A$ is symmetric. 
Given an undirected graph, a triangle is a set of three distinct nodes $\{i,j,k\}$ such that $a_{ij}=a_{jk}=a_{ik}=1$. The TC problem computes the exact number of triangles $tc$, which can be determined via the following identity \cite{Harary1969, graph_theory}: 
\begin{equation}
    tc = \frac{1}{6}\sum_{i = 0}^{N-1}\sum_{j = 0}^{N-1}\sum_{k = 0}^{N-1} a_{ij}a_{jk}a_{ik},
    \label{eq:tc}
\end{equation}
where the factor $\frac{1}{6}$ accounts for the fact that each triangle $\{i,j,k\}$ is counted exactly $3! = 6$ times in the triple sum. To avoid redundant computation, we can restrict the summation in Equation (\ref{eq:tc}) to $i<j<k$, i.e. we take only terms from the upper triangular part of the adjacency matrix:
\begin{equation}
    \label{eq:tribit_simple}
    tc = \sum_{i=0}^{N-1}\sum_{j=i}^{N-1} \sum_{k=j}^{N-1}a_{ij}a_{jk}a_{ik}.
\end{equation}
Despite its simplicity, Equation (\ref{eq:tribit_simple}) is computationally expensive, requiring $O(N^3)$ operations. Moreover, for sparse graphs, the vast majority of these products evaluate to zero, leading to significant computation waste.

\subsection{Tensor Core Units (TCUs)}
\label{sub:tcus}
TCUs \cite{DBLP:journals/corr/abs-1803-04014} are special hardware units in modern GPUs designed to accelerate dense matrix-matrix multiplication (GEMM) operations. They have been successfully exploited to accelerate other workloads such as stencil computations \cite{10.1145/3243176.3243192,10.1145/3627535.3638476, 10.1145/3524059.3532392}, FFT\cite{10.1109/PACT52795.2021.00032, li2021tcfftacceleratinghalfprecisionfft, inproceedings}, sparse matrix-matrix multiplication (SpMM)\cite{10.1145/3620666.3651378}, and sparse matrix-vector multiplication (SpMV)\cite{10.1145/3581784.3607051}. Moreover, TCUs play a central role in the training and inference of deep neural networks \cite{micikevicius2018mixedprecisiontraining}, including large language models (LLMs), where GEMM computations constitute a significant portion of the workload. 

While the first TCU implementations exclusively supported floating-point operations, the most recent TCUs include support for bitwise operations. A key example is the \texttt{mma.m8n8k128} instruction \cite{nvidia-ptx-70}, which is supported by PTX v7.0 and subsequent PTX versions. This instruction multiplies an $8\times128$-bit matrix $A$ by a $128\times8$-bit matrix $  B  $. Each thread in a warp holds a 32-bit fragment and computes two elements of the resulting $8\times8$ output matrix $C$. 
These bitwise capabilities have been exploited to successfully accelerate tasks such as breadth-first search (BFS)  \cite{10.1145/3710848.3710859}, where graph adjacency can be uniquely represented by a binary matrix, as well as binarized neural networks \cite{DBLP:journals/corr/abs-2006-16578}.
However, the potential of bitwise TCUs for accelerating triangle counting remains unexplored, since it requires carefully designed data structures and thread management strategies that leverage TCUs' bitwise instructions.
This is the first paper to propose a method that not only leverages these instructions, but also minimizes memory storage consumption and CPU-GPU data movement.

\subsection{Approaches for Triangle Counting on GPUs}
\label{sub:analysissota}




Several approaches have been proposed for efficiently running TC on GPUs \cite{Green2014FastTC, gpu_green_2012, 8665796_2018, Pandey_2021, yasar2020blockbasedtrianglecountingalgorithm, 11153046, 2025-SCBV}. 
Among these, ToT~\cite{11153046} and WeTriC \cite{2025-SCBV} are among the most recent approaches, delivering significantly better performance than earlier methods.
ToT~\cite{11153046} is the first approach leveraging TCUs rather than CUDA cores to run the TC kernel. To do so, ToT reformulates the TC problem as a sequence of sparse matrix operations that run on TCUs. 
ToT relies on half-precision floating-point arithmetic.
Our experimental campaign demonstrates that ToT incurs inaccurate results (Section \ref{sec:correctness}) and large memory footprint consumption (Section \ref{sub:memory}). 
WeTriC \cite{2025-SCBV} is a parallel algorithm that maps individual wedges to threads using an array that keeps track of per-vertex wedge counts.
WeTriC leverages binary searches \cite{10.1145/321119.321120} to determine whether wedges intersect with node triangles or not. 
Our experiments indicate that the main issue of WeTriC is its costly preprocessing phase, where per-vertex wedge counts are identified (Section \ref{sub:memory}). 
bbTC \cite{yasar2020blockbasedtrianglecountingalgorithm} is a remarkable TC approach that partitions not only the adjacency matrix of the graph, but also the set of triangles itself. It reformulates the TC problem into fine-grained, independent tasks that can be streamed asynchronously to both multi-core CPU and GPU devices, leveraging all the resources available in heterogeneous architectures.
However, our evaluation (Section \ref{sec:perf}) indicates that the frequent data transfers between the multi-core CPU and the GPU notably degrades its performance.


In conclusion, previous approaches suffer from (i) large memory consumption; (ii) costly graph preprocessing overheads; and (iii) large data movement costs within heterogeneous platforms integrating multi-core CPU and GPU devices.  
In addition, there is no previous approach exploiting bitwise TCU instructions, which fit naturally with graph algorithms and have already been successfully applied to algorithms such as BFS \cite{10.1145/3710848.3710859}.
The \alg algorithm overcomes these issues by (1)
leveraging highly compressed, fast-to-generate data structures that are specifically designed for TC and represent the graph’s adjacency matrix using bitmaps, which dramatically reduces the memory footprint; and (2) exploiting the support of GPU Tensor Core Units (TCUs) for fast bitwise operations.

\begin{figure*}[t]
    \vspace{-0.6cm}
    \centering
    \includegraphics[width=\textwidth]{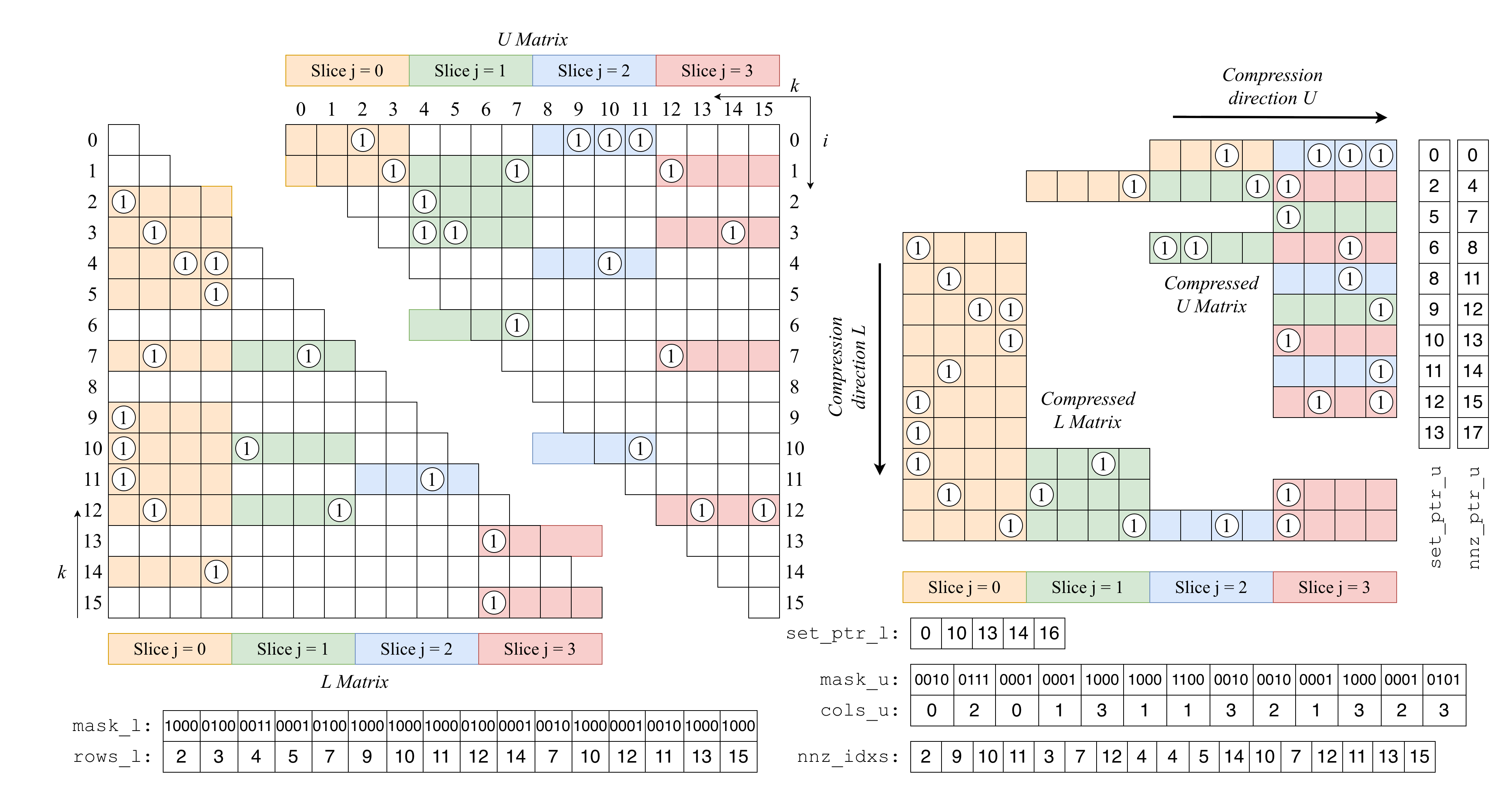}
    \vspace{-0.8cm}
    \caption{Illustration of the compressed data structures (see Section~\ref{sub:data}).} 
    \label{fig:tribit_big_diagram}
    \vspace{-0.5cm}
\end{figure*}

\section{\alg}
\label{sec:tribit}
This section describes the \alg algorithm for efficiently counting triangles in large graphs.
Section~\ref{sec:foundation} describes the mathematical foundations of \alg, Section~\ref{sub:data} presents the novel data structures used by \alg, Section~\ref{sub:sequential_kernel} describes the sequential formulation of \alg, Section~\ref{sub:parallel_kernel} illustrates the efficient parallelization of \alg for a single GPU,
Section~\ref{sec:multigpu} describes the multi-GPU \alg, and
Section~\ref{sec:preprocess} explains the preprocessing stage of \alg.

\subsection{Mathematical Foundations of \alg}
\label{sec:foundation}
The foundation of \alg is the reformulation of Equation (\ref{eq:tribit_simple}) as a collection of dot products between binary vectors of fixed length $S$.
While $S$ can be arbitrarily set to any positive integer number, we assume $S=32$ for the rest of the paper without loss of generality. The choice of $S=32$ is motivated by hardware considerations such as the number of threads within a warp in NVIDIA architectures. 
\alg partitions the $j$-loop of  Equation (\ref{eq:tribit_simple}) into batches of 32 elements:
\begin{equation}
\label{eq:batched}
tc = \sum_{i=0}^{N-1}\sum_{j=\lfloor i/32 \rfloor}^{N/32 -1}\sum_{k=32j}^{N-1}a_{ik}(\mathbf{r}_{ij} \cdot\mathbf{c}_{jk}),
\end{equation}
where $\mathbf{r}_{ij}$ and $\mathbf{c}_{jk}$ are binary vectors of size 32 defined as
$\mathbf{r}_{ij} = (a_{i,32j}, \dots, a_{i, 32j+31})$ and $\mathbf{c}_{jk} = \left(a_{32j, k}, \dots, a_{32j+31, k}\right)^T$, and $a_{ik}$ is a binary scalar. In Equation~(\ref{eq:batched}), we assume that $N$ is a multiple of $S=32$ without loss of generality, since zero-padding can be trivially added to the adjacency matrix without affecting the value of $tc$.



The vector $\mathbf{r}_{ij}$ represents the $j$-th 32-bit chunk of the $i$-th row of the strictly upper-triangular part of the adjacency matrix A ($U$) and, similarly, $\mathbf{c}_{jk}$ corresponds to the $j$-th 32-bit chunk of the $k$-th column of $U$. 
Since matrix $A$ is symmetric, $\mathbf{c}_{jk}$ is also equivalent to the $j$-th 32-bit chunk of the $k$-th row of the strictly lower-triangular part of $A$, $L$. We frequently use this latter interpretation throughout this work for convenience.

\subsection{\alg Data Structures}
\label{sub:data}

The fundamental data structures used by \alg are the collections of 32-bit binary vectors $\mathbf{r}_{ij}$ and $\mathbf{c}_{jk}$, as described in Equation~(\ref{eq:batched}).
Since these collections of vectors are largely sparse, we express them in the following way:

\textbf{Compressed Sparse Row (CSR) for row bitmaps}: non-zero $\mathbf{r}_{ij}$ vectors stored as 32-bit unsigned integers (\texttt{mask\_u}) with their column indices (\texttt{cols\_u}) and row pointers (\texttt{set\_ptr\_u}). 
These column indices and row pointers refer to the positions of the 32-bit binary vectors within the connectivity matrix $A$.
Empty 32-bit row segments can be skipped entirely (see end of Section~\ref{sub:sequential_kernel}).

\textbf{Compressed Sparse Column (CSC) for column bitmaps}: non-zero $\mathbf{c}_{jk}$ vectors stored as 32-bit unsigned integers (\texttt{mask\_l}) with their row indices (\texttt{rows\_l}) and column pointers (\texttt{set\_ptr\_l}). Empty 32-bit column segments cannot be safely skipped (see end of Section~\ref{sub:sequential_kernel}).

Storing both row and column bitmaps is partially redundant, as any binary vector $\mathbf{r}_{ij}$ of $U$ appears transposed in $L$. However, storing them both significantly simplifies \alg, as it makes it possible for every required 32-bit chunk in Equation~(\ref{eq:batched}) to be accessed directly via simple index calculations, without needing to transpose or recompute bit positions.

Besides the 32-bit binary vectors $\mathbf{r}_{ij}$ and $\mathbf{c}_{jk}$, \alg requires the collection of $a_{ik}$ binary values to evaluate Equation~(\ref{eq:batched}). Since products $a_{ik}(\mathbf{r}_{ij} \cdot\mathbf{c}_{jk})$ for which $a_{ik} = 0$ can be skipped, we only store non-null binary scalars $a_{ik}$. We keep these binary scalars in the following way:

\textbf{CSR for non-null edge indices $a_{ik}$}: we store the column indices $k$ of non-zero $a_{ik}$ entries in an array (\texttt{nnz\_idxs}), as well as the corresponding row pointers (\texttt{nnz\_ptr\_u}). Empty rows can be omitted, as long as the corresponding entries in the row bitmaps are also omitted for consistency (see end of Section~\ref{sub:sequential_kernel}).


The data structures described in this section are depicted in Figure~\ref{fig:tribit_big_diagram}. On the left-hand side, the data are shown in their original dense representation (before zero elimination). On the right-hand side, the \alg data structures are shown: all empty bitmaps are removed from $U$ and $L$, and the remaining non-zero chunks are packed row-wise and column-wise, respectively, along with the column position of the 1-bit coefficients in $U$ (\texttt{nnz\_idxs} and \texttt{nnz\_ptr\_u}). Bitmaps in Figure~\ref{fig:tribit_big_diagram} are reduced to 4-bit expressions for readability.


\subsection{The Sequential \alg Kernel}
\label{sub:sequential_kernel}

\begin{figure}[t]
    \centering
    \vspace{-0.5cm}
    \includegraphics[width=\columnwidth]{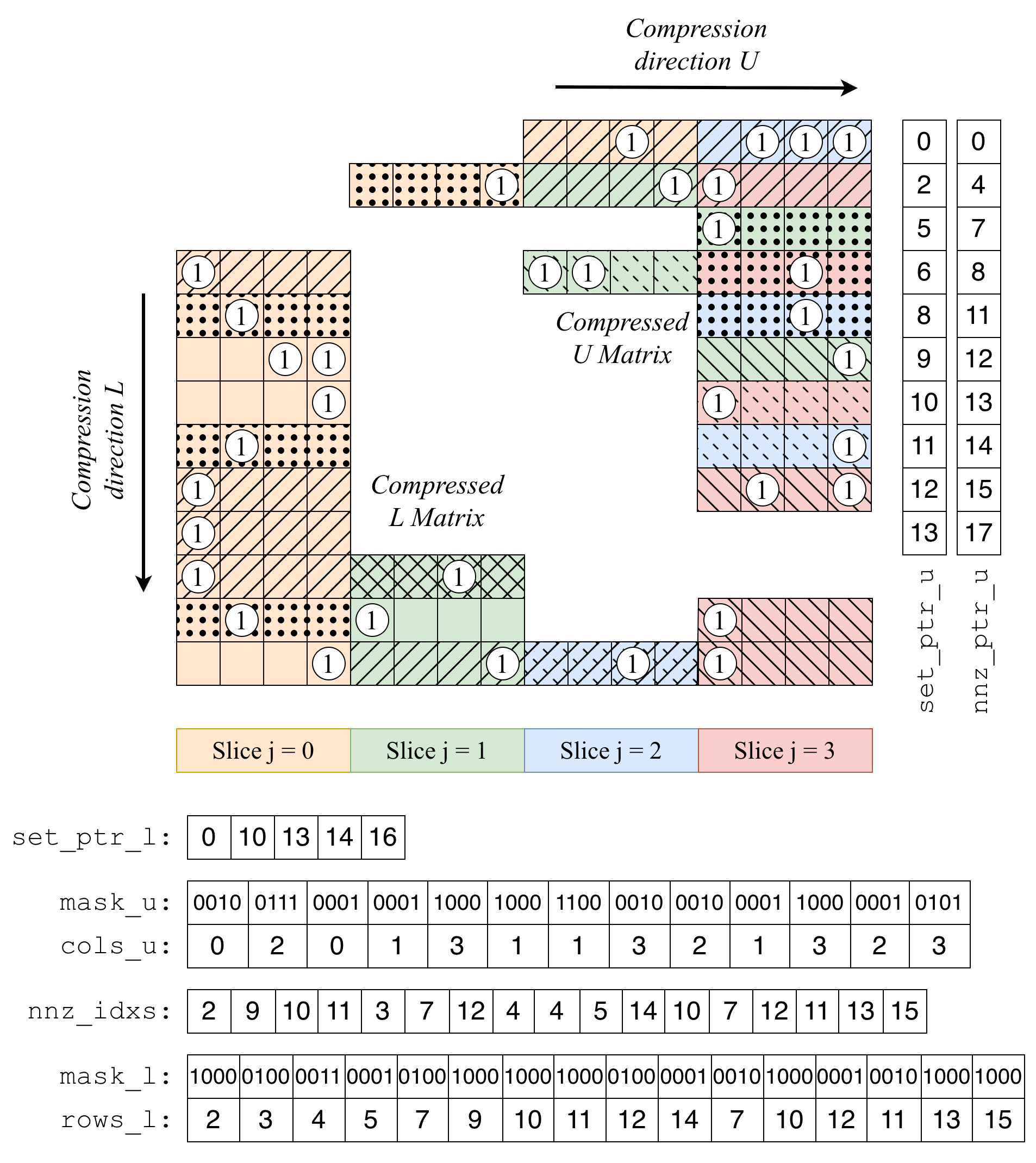}
    \vspace{-0.75cm}
    \caption{The sequential \alg algorithm (see Section~\ref{sub:sequential_kernel}).}
    \label{fig:tribit_small_diagram}
\end{figure}

\setlength{\textfloatsep}{3pt}
\begin{algorithm}
\small
\caption{\alg Sequential Kernel}
\label{alg:sequential}
\begin{algorithmic}[1]
\State \textbf{Inputs:}
\begin{itemize}[leftmargin=10pt]
    \item CSR for $U$ bitmaps: \texttt{(mask\_u, cols\_u, set\_ptr\_u)}
    \item CSC for $L$ bitmaps: \texttt{(mask\_l, rows\_l, set\_ptr\_l)}
    \item CSR for \textit{nnz}: \texttt{(nnz\_idxs, nnz\_ptr\_u)}
\end{itemize}

\State $tc \gets 0$
\For {$i = 0$ to $len(\texttt{set\_ptr\_u})-1$} 
    \For {$j\_iter = \texttt{set\_ptr\_u}[i]$ to $\texttt{set\_ptr\_u}[i+1]$}
        \State $j\gets \texttt{cols\_u}[j\_iter]$
        \State $slice\_u \gets \texttt{mask\_u}[j\_iter]$
        \For {$k\_iter = \texttt{nnz\_ptr\_u}[i]$ to $\texttt{nnz\_ptr\_u}[i+1]$}
            \State $k \gets \texttt{nnz\_idxs}[k\_iter]$
            \If{$32j > k$}
            \State \textit{continue}
            \EndIf
            \State $start \gets \texttt{set\_ptr\_l}[j]$
            \State $end \gets \texttt{set\_ptr\_l}[j+1]$
            \State $idx\_l \gets binary\_search(start, end, 
            \texttt{rows\_l}, k)$
            \If {$idx\_l\text{ is found}$}
                \State $slice\_l\gets\texttt{mask\_l}[idx\_l]$
                \State $tc \gets tc + \text{popc}(slice\_u \,\&\, slice\_l)$ \Comment{Num. 1-bits}
            \EndIf
        \EndFor
    \EndFor
\EndFor
\State \Return $tc$
\end{algorithmic}
\end{algorithm}


Sequential \alg, which we display in Algorithm \ref{alg:sequential}, slices the upper-triangular matrix $U$ row by row, where each row $i$ is independent from the others (line 3). For each $i$, \alg iterates over pairs $(j,k)$, where $j$ indicates the position of a 32-bit slice in row $i$ of $U$ and $k$ gives the position of a non-zero bit in the same row (loops in lines 4 and 7, respectively). Because the condition $32j \leq k$ in Equation~(\ref{eq:batched}) must hold (lines 9 and 10), the iteration over $k$ only considers non-null coefficients that lie in the same slice as $j$ or to its right in the $U$ matrix.  
For example, if we consider row $i=0$ of $U$ in Figure~\ref{fig:tribit_big_diagram}, the $k$ iteration concerning the first slice in $j=0$ will traverse $k = 2,9,10,11$, i.e. the $k$ values of all the non-zero coefficients located within or to the right of the corresponding bitmap. 
Similarly, for row $1$ in Figure~\ref{fig:tribit_big_diagram} the first 32-bit slice (in $j=0$) requires traversing $k = 3,7,12$, and the second bitmap (in $j=1$) needs to access position with $k$ values $7$ and $12$; the value $3$ is ignored because it lies to the left of the bitmap. 
The data structures described in Section~\ref{sub:data} make it possible to restrict the $k$ iteration to only the non-zero values, significantly increasing efficiency.


Given a pair  of values $(j,k)$ obtained in lines 5 and 8 of Algorithm~\ref{alg:sequential}, respectively, the bitmap  $\mathbf{r}_{ij}$ can be obtained from \texttt{mask\_u} (line 6). The remaining factor $\mathbf{c}_{jk}$ in Equation~(\ref{eq:batched}) is also uniquely determined by performing a binary search \cite{10.1145/321119.321120} within the column $j$ of $L$, targeting row $k$ (line 14 in Algorithm~\ref{alg:sequential}). 
Since $L$ is stored in CSC format (Section~\ref{sub:data}), the search can be performed over a contiguous range of row indices that are sorted in increasing order within a single column (from $\texttt{set\_ptr\_l}[j]$ to $\texttt{set\_ptr\_l}[j+1]$). 
This approach leverages cache spatial locality, as traversing the column requires a stride-1 memory access pattern.

If row $k$ does not exist in column $j$ of matrix $L$ (i.e. $idx\_l$ is not found), then $\mathbf{c}_{jk}$ is zero and the product can be skipped. Otherwise, \alg performs $\mathbf{r}_{ij} \cdot \mathbf{c}_{jk}$ via an AND operation and a \textit{popcount}, which counts the number of 1-bits within a bitmap  (line 17 in Algorithm~\ref{alg:sequential}). Finally, the result is accumulated in the $tc$ variable.

Figure~\ref{fig:tribit_small_diagram} provides a graphical representation of the \alg algorithm. Each $j$ index is assigned to a color and, for a given non-zero slice $\mathbf{r}_{ij}$ of $U$, the shading indicates the slices $\mathbf{c}_{jk}$ in column $j$ of $L$ with which $\mathbf{r}_{ij}$ must be multiplied. These shadings may overlap in $L$ when two distinct slices of $U$ are matched against the same slice in $L$. For example, an $L$ slice at $j=1$ is shaded twice with two orthogonal diagonal patterns. Similarly, in slice $j=2$, a dotted diagonal pattern is mixed with an orthogonal diagonal pattern defined by straight lines.
We provide a couple of examples based on Figure~\ref{fig:tribit_small_diagram} to illustrate the operation of sequential \alg.

\textbf{Example 1}. The second non-zero element of row $1$ in $U$ is stored as $\mathbf{r}_{11} = 0001$. The $k$ values to consider are for those ones lying at or to the right of $\mathbf{r}_{11}$,
i.e., $k = 7, 12$. 
The bitmap in column $j = 1$ of $L$ for $k = 7$ is $0010$, and for $k = 12$ it is $0001$ (Figure \ref{fig:tribit_big_diagram}), both indicated by the same shading as $\mathbf{r}_{11}$ (i.e. the increasing diagonal pattern). We then compute $\text{popc}(0001\&0010) = 0$, $\text{popc}(0001\&0001) = 1$, and update the triangle count value by doing $tc \gets tc + 0 + 1$.

\textbf{Example 2}. The second non-zero bitmap of row $0$ in $U$ is $\mathbf{r}_{02} = 0111$, which corresponds to the slice with $j=2$. $k$ values to consider are $9,10,11$. Among these $k$ values, the only non-zero row segment corresponds to $k=11$, which is the $0010$ bitmap in column $j = 2$ of $L$, indicated by the shading of $\mathbf{r}_{02}$ (i.e. the increasing diagonal pattern). 
In this case, \alg performs $\text{popc}(0111\&0010)=1$ and $tc\gets tc+1$.

\alg makes no assumption concerning the order of rows in $U$. 
Since processing a specific $U$ row is independent of the other rows, we do not need to store empty $U$ rows and we can therefore assume without loss of generality that $U$ has no empty rows. 
In contrast, column order in $L$ matters, because binary searches must be performed within the correct column $j$, which means that empty $L$ columns cannot be removed.

\subsection{The Parallel \alg Kernel for a Single GPU}
\label{sub:parallel_kernel}

\begin{figure*}[t]
    \centering
    \includegraphics[width=\textwidth]{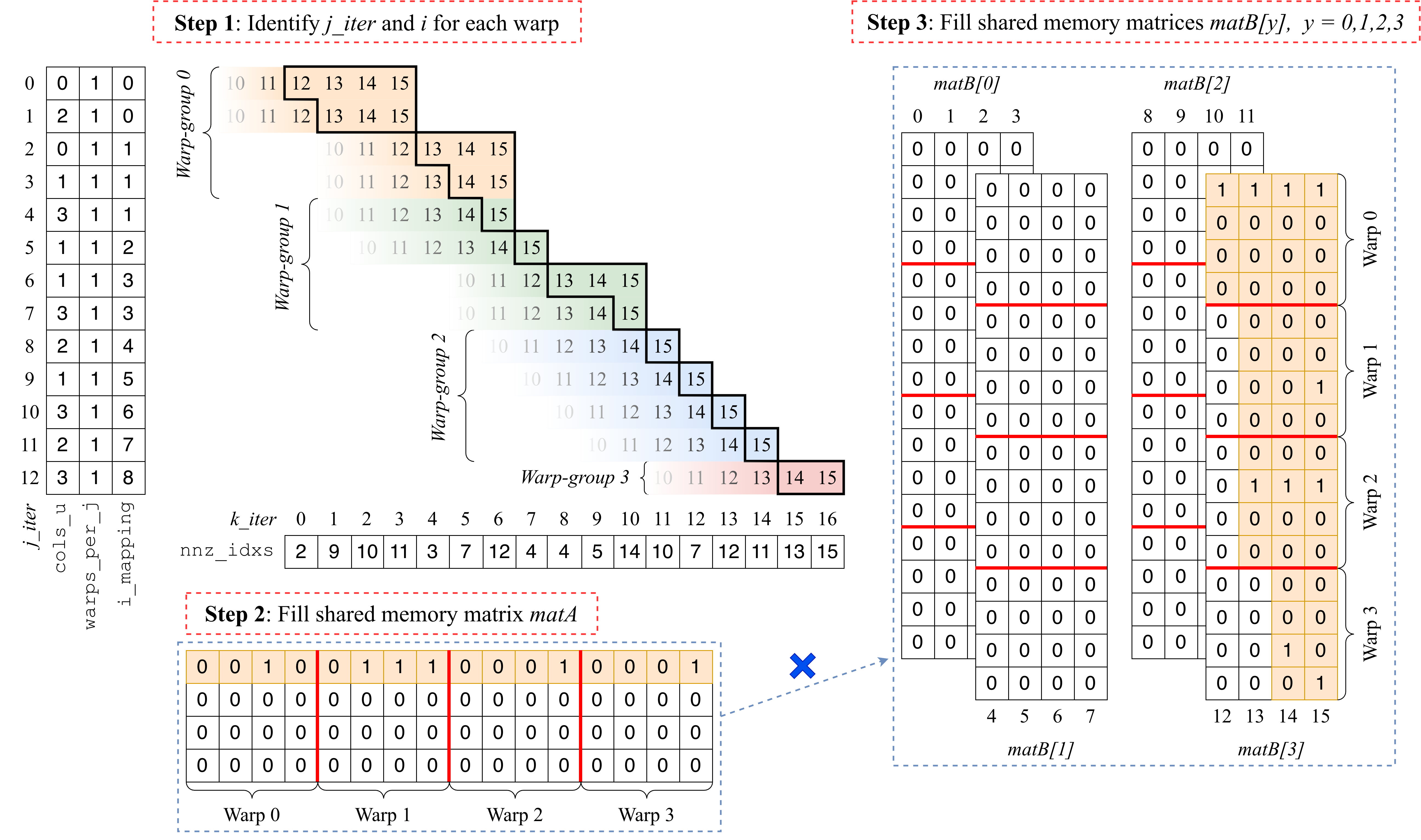}
    \vspace{-0.75cm}
    \caption{The parallel \alg algorithm (see Section~\ref{sub:parallel_kernel}).}
    \vspace{-0.5cm}
    \label{fig:tcus}
\end{figure*}

\newcommand{\commentspace}{1.5mm}

\setlength{\textfloatsep}{3pt}
\begin{algorithm}
\small
\caption{\alg Parallel Kernel}
\label{alg:parallel}
\begin{algorithmic}[1]

\State \textbf{Inputs:}
\begin{itemize}[leftmargin=10pt]
    \item CSR for $U$ bitmaps: \texttt{(mask\_u, cols\_u, set\_ptr\_u)}
    \item CSC for $L$ bitmaps: \texttt{(mask\_l, rows\_l, set\_ptr\_l)}
    \item CSR for \textit{nnz}: \texttt{(nnz\_idxs, nnz\_ptr\_u)}
    \item \scalebox{1}{\texttt{acc\_warps\_per\_j}} \Comment{Acc. Num. of warps for $j\_iter$}
    \item \texttt{i\_mapping} \Comment{Vector mapping $j\_iter \to i$}
    \item $matA, matB, matC$ \Comment{Shared memory matrices for TCUs}
    \item Atomic counter $tc$
\end{itemize}

\State \textbf{Thread layout:}
\begin{itemize}[leftmargin=10pt]
    \item \texttt{global\_warp\_id}\Comment{Warp ID across all warps}
    \item $t = \texttt{threadIdx.x}$ \Comment{Lane ID within warp, $0 \leq t < 32$}
    \item $w = \texttt{threadIdx.y}$ \Comment{Warp ID within block, $0 \leq w < 4$}
\end{itemize}

\vspace{\commentspace}
\State $\triangleright$\textbf{ Step 1: find $j\_iter$ and row $i$ of $U$ for each warp}
\State $start\gets 0$
\State $end\gets len(\texttt{cols\_u})$
\State $target\gets\texttt{global\_warp\_id}$
\State \scalebox{0.93}{$j\_iter\gets binary\_search(
start, end, \texttt{acc\_warps\_per\_j},target)$}

\State $i \gets \texttt{i\_mapping}[j\_iter]$

\vspace{\commentspace}
\State $\triangleright$ \textbf{Step 2: load $U$ slices into $matA$ register}
\If{$t<8$ and $w<4$}
    \State $A\_idx\gets \texttt{matA\_index}(t,w)$
    \State $matA[A\_idx] \gets (t == 0)\hspace{1mm} ? \hspace{1mm}\texttt{mask\_u}[j\_iter] : 0$
\EndIf

\vspace{\commentspace}
\State $\triangleright$ \textbf{Step 3: load $L$ slices into $matB$ registers}
\If{$t<32$ and $w<4$}
    \State $k\_iter \gets \texttt{get\_k\_iter}(i, t)$
    \State $B\_idx \gets \texttt{matB\_index}(t, w)$
    \If{$\texttt{nnz\_ptr\_u}[i] \leq k\_iter < \texttt{nnz\_ptr\_u}[i+1]$}
        \State $j \gets \texttt{cols\_u}[j\_iter]$
        \State $k \gets \texttt{nnz\_idxs}[k\_iter]$
        \State $start \gets \texttt{set\_ptr\_l}[j]$
        \State $end \gets \texttt{set\_ptr\_l}[j+1]$
        \State $idx\_l \gets binary\_search(start, end, \texttt{rows\_l}, k)$
        \State $matB[B\_idx] \gets (idx\_l\text{ is found})\hspace{1mm}?\hspace{1mm}mask\_l[idx\_l]:0$
    \Else
        \State $matB[B\_idx] \gets 0$
    \EndIf
\EndIf
\State \texttt{\_\_syncthreads()}

\vspace{\commentspace}
\State $\triangleright$ \textbf{Step 4: call four bitwise TCUs simultaneously, one per warp}

\State $\texttt{mma.m8n8k128}(matA, matB[w], matC[w])$ 
\State \texttt{\_\_syncthreads()}

\vspace{\commentspace}
\State $\triangleright$\textbf{ Step 5:  add result to $tc$}
\If{$w == 0$}
    \State $result \gets$ sum of all values of $matC$
    \State $\texttt{atomicAdd}(tc, result)$
\EndIf
\end{algorithmic}
\end{algorithm}

This section proposes a parallelized version of the sequential \alg kernel (Section \ref{sub:sequential_kernel}) that efficiently performs triangle counting on a single GPU. The parallel \alg kernel is detailed in Algorithm~\ref{alg:parallel} and uses a specific thread layout consisting of groups of four warps. Each thread involved in running parallel \alg processes a pair $(j,k)$, identifies the corresponding $\mathbf{c}_{jk}$ in $L$, and stores bitmaps $\mathbf{r}_{ij}$ and $\mathbf{c}_{jk}$ into the TCU registers $matA$ and $matB$. Lastly, parallel \alg runs four bitwise TCUs simultaneously, one per warp, and updates the triangle counter $tc$ accordingly.


As explained in Section~\ref{sub:sequential_kernel} (first paragraph), each slice $j$ in matrix $U$ must be checked against all non-zero bitmaps that lie in the same slice or to its right ($32j \leq k$) for all rows $i$ of $U$. At the adjacency matrix level, these $(j,k)$ pairs form a triangular region with irregular indentations for a given $i$. The concatenation of these triangular regions across all $i$ yields the map of all pairs $(j,k)$ that \alg must process. This is shown in the upper-left part of Figure~\ref{fig:tcus} for the same case used in Figures~\ref{fig:tribit_big_diagram} and~\ref{fig:tribit_small_diagram}, where the $(j,k)$ pairs lie within the thick dark borders. 
This representation is particularly useful, as parallel \alg must traverse all the entries of this multi-triangular structure using groups of four warps.

As shown in Figure~\ref{fig:tcus}, each warp within a group processes a contiguous segment of a row and is therefore assigned to a fixed slice $j$. 
When a row is too wide, multiple warps are assigned to the same $j$ to fully cover it. Four contiguous warps constitute a warp group, represented by a distinct color in Figure~\ref{fig:tcus}.
Per each $(j,k)$ pair, the upper-left part of Figure~\ref{fig:tcus} shows the corresponding lane IDs within each warp (e.g., 12, 13, 14, and 15) to illustrate how individual threads map to specific positions. For clarity, warps in Figure~\ref{fig:tcus} are reduced from 32- to 16-thread vectors.

The workflow of parallel \alg is detailed in Algorithm~\ref{alg:parallel}. This workflow is split into five steps.

\textbf{Step 1 (Lines 3 to 8).}
Each warp is uniquely identified by \texttt{global\_warp\_id}, but mapping it to its corresponding $i$ value (i.e., triangular region) is nontrivial due to the irregular layout. To address this, we perform a binary search (line 7 of Algorithm~\ref{alg:parallel}) over a precomputed array \texttt{acc\_warps\_per\_j}, which stores cumulative warp counts per slice $j$, to identify the $j\_iter$ value assigned to the warp. Then, the corresponding $i$ value is obtained through a precomputed mapping (line 8).

\textbf{Step 2 (Lines 9 to 13).} A collection of 32 threads stores the corresponding $\texttt{mask\_u}[j\_iter]$ bitmaps into the first row of register $matA$ (line 12). 
The remaining rows of $matA$ are not used, as using them would require searching for additional $\mathbf{r}_{ij}$ bitmaps matching with the same $\mathbf{c}_{jk}$. The low probability of this scenario does not compensate its search overhead.


Figure~\ref{fig:tcus} represents Step 2 in its bottom left plot. The sizes of the $matA$ registers have been reduced from $8\times128$ to $4\times16$ for readability. In the plot, the warp with $\texttt{global\_warp\_id} = 0$ (the first warp) is assigned to $j\_iter = 0$ in Step 1, so $\texttt{mask\_u}[j\_iter] = \texttt{mask\_u}[0] = 0010$ is placed in the first row of $matA$. Likewise, $0111$, $0001$, and $0001$ are the bitmaps in $\texttt{mask\_u}$ assigned to warps $1$, $2$, and $3$, respectively, and they are also loaded into $matA$.



\textbf{Step 3 (Lines 14 to 29).} All four warps (128 threads) collaborate to store $\mathbf{c}_{jk}$ bitmaps into the four registers $matB[0]$, $matB[1]$, $matB[2]$, and $matB[3]$ (we will sometimes refer to the horizontal stacking of these four matrices as simply $matB$). In particular, the thread with lane ID $t$ and warp ID $w$ performs a binary search in column $j$ of $L$, targeting the bitmap with row $k$ (line 23), and stores the resulting $\texttt{mask\_l}$ bitmap in column $t$ and portion $w$ of $matB$ (line 24). Since all threads within a warp search within the same column of $L$, the binary search exploits cache spatial locality and reduces memory traffic.

This step is graphically represented in the right plot of Figure~\ref{fig:tcus}. Dimensions are reduced from $128 \times 8$ to $16 \times 4$, similar to $matA$. As explained in the first paragraph of Section~\ref{sub:sequential_kernel}, bitmap $\texttt{mask\_u}[0]=0010$ has to be matched against $k = 2,9,10,11$, which correspond, respectively, to elements $\texttt{mask\_l}[k\_iter]= 1000,1000,1000$, and $1000$ (see Example 1 and Example 2 in Section~\ref{sub:sequential_kernel}). These elements are then placed in portions of $matB$ corresponding to warp $0$ so that they can be multiplied by $\texttt{mask\_u}[0]=0010$. The same rule applies for other bitmaps.

\textbf{Step 4 (Lines 30 to 32).} After both $matA$ and $matB$ are appropriately filled with $\mathbf{r}_{ij}$ and $\mathbf{c}_{jk}$ bitmaps, respectively (Steps 2 and 3), parallel \alg runs the \texttt{mma.m8n8k128} instruction four times in parallel, multiplying the value stored in register $matA$ by the values held by registers $matB[0]$, $matB[1]$, $matB[2]$, and $matB[3]$ (line 31). This is performed by the four warps of the warp group simultaneously. The results are stored in registers $matC[0]$, $matC[1]$, $matC[2]$, and $matC[3]$.

\textbf{Step 5 (Lines 33 to 37).} Warp $w=0$ accumulates all values of $matC$ into a local variable $result$ (line 35). Since rows $1,2,\dots,7$ of $matA$ are empty, only the first row of each $matC[i]$ register contains non-zero values, i.e., the reduction involves $8\times 4 = 32$ integer values. Lastly, the $tc$ variable is incremented by $result$ atomically (line 36).

\subsection{Multi-GPU \alg}
\label{sec:multigpu}
We propose a multi-GPU version of \alg, particularly designed to manipulate large graphs exceeding the memory capacity of a single GPU. The multi-GPU approach splits the upper matrix $U$ of the graph into $P$ equal-sized column groups. We then define a \textit{task} as a pair $(J,K)$, $0\leq J\leq K<P$, where $J$ and $K$ are indices that iterate over the column groups of $U$. For a given task, only the data in column groups $J$ and $K$ is sent to the corresponding GPU at a time. From the data in group $J$, we build \texttt{(mask\_u, cols\_u, set\_ptr\_u)}; from the data in group $K$, we build \texttt{(nnz\_idxs, nnz\_ptr\_u)}. The structure \texttt{(mask\_l, rows\_l, set\_ptr\_l)} is also built from data in column group $K$, since all binary searches required (line 32 of Algorithm~\ref{alg:parallel}) can be performed exclusively on data within this column group due to the nature of \alg. The process of building these data structures, although now involving two sets of data (column groups $J$ and $K$), is almost identical to that explained in Algorithm~\ref{alg:preprocessing}.

Processing independent tasks at a time allows for the partitioning of the total \alg workload. Moreover, to avoid large partition overheads, we merge consecutive tasks into a larger one if the number of non-zero entries involved does not surpass a predefined threshold. Finally, the algorithm assigns each task to a different GPU via dynamic scheduling \cite{10.1145/321738.321743, Chetto1990DynamicSO}. Since each task involves a subset of data in $U$ and not the whole matrix, we avoid out-of-memory (OOM) errors.

\subsection{\alg Preprocessing Phase}
\label{sec:preprocess}

The preprocessing stage of \alg involves constructing all data structures described in Section~\ref{sub:data}, as well as \texttt{acc\_warps\_per\_j} and \texttt{i\_mapping}, which are introduced in Section~\ref{sub:parallel_kernel}. We construct these structures directly on GPU by leveraging the highly optimized libraries Thrust \cite{thrust} and, more importantly, CUB \cite{cub}. The details of this preprocessing are described in Algorithm~\ref{alg:preprocessing}. 
In the pseudocode, any expression involving the index $i$ represents an independent kernel, and massive parallelism across GPU threads is used to compute all $i$ entries of the vector.



Algorithm~\ref{alg:preprocessing} receives the list of coordinates \texttt{rows}, \texttt{cols} in Matrix Market (\texttt{.mtx}) format \cite{boisvert1996matrix}. When loading the pair $(\texttt{rows}[i],\texttt{cols}[i])$ into memory, \alg swaps the values if $\texttt{rows}[i] < \texttt{cols}[i]$, effectively ignoring edge direction (unnecessary for triangle counting) and storing the graph adjacency matrix in lower triangular form.

\textbf{Step 1 (Lines 2 to 4 in Algorithm~\ref{alg:preprocessing}).} Converting the directed graph to an undirected graph can introduce duplicate edges, which are removed in line 4. Presorting data (line 3) is necessary for efficient duplicate removal.

\textbf{Step 2 (Lines 5 to 13)}. Per each edge, \alg computes an index $\texttt{idxs}[i]$ indicating the corresponding slice (line 6) and a 32-bit element $\texttt{mask\_l}[i]$ (line 7) indicating the position of the edge within its slice. The pairs $(\texttt{idxs}[i], \texttt{mask\_l}[i])$ are then sorted by $\texttt{idxs}$ (line 8), and masks with the same index (i.e., belonging to the same slice) are merged into a single bitmap using a bitwise OR, effectively compressing both \texttt{idxs} and \texttt{mask\_l} (line 9). $\texttt{rows\_l}$ is simply extracted from the compressed $\texttt{idxs}$ array (line 10). Lastly, $\texttt{set\_ptr\_l}$ is constructed by counting column frequencies (line 12), followed by a cumulative sum. 

\textbf{Step 3 (lines 14 to 22)}. This step is analogous to Step 2. However, we leverage run-length encoding (RLE) \cite{Golomb1966RunlengthE, Tanaka1982EfficientRE, RLE_beenker} (line 21) instead of a frequency-based approach for constructing $\texttt{set\_ptr\_u}$, as empty rows in $U$ can be safely skipped (see the end of Section~\ref{sub:sequential_kernel}). 

\textbf{Step 4 (Lines 23 to 28)}. $\texttt{nnz\_long}$ stores the number of bits in each value of $\texttt{mask\_u}$ (line 24). 
The accumulated sum of this vector (line 25) corresponds to the indentations in Figure~\ref{fig:tcus}. Together with $\texttt{nnz\_ptr\_u}$, these values are used to compute the number of warps required per each $j$ (line 26).
Finally, we fill \texttt{i\_mapping} using parallel binary searches.

\textbf{Step 5 (Lines 29 to 31)}. $\texttt{nnz\_idxs}$ is exactly $\texttt{cols}$ (line 30). Additionally, $\texttt{nnz\_ptr\_u}$ is a subset of $\texttt{nnz\_long}$ computed in Step 4 (line 31).

The largest computational overhead in Algorithm~\ref{alg:preprocessing} comes from the three sorting passes in lines 3, 8, and 18. To reduce this, we use the radix sort \cite{seward1954information, 10.1145/297096.297136, McIlroy1993EngineeringRS} of the CUB library \cite{cub}, which sorts data of a fixed precision in linear time.

\setlength{\textfloatsep}{3pt}
\begin{algorithm}
\small
\caption{Preprocessing of \alg}
\label{alg:preprocessing}
\begin{algorithmic}[1]
\State \textbf{Inputs:}
\begin{itemize}[leftmargin=10pt]
    \item Edge coordinates in \texttt{.mtx} format stored in \texttt{rows}, \texttt{cols}.
    \item Number of vertices $|V|=N$. Suppose $N\%32=0$ $\textit{w.l.o.g}$.
    \item Number of edges $|E| = \texttt{nnz}$.
\end{itemize}

\vspace{\commentspace}
\State $\triangleright$ \textbf{Step 1: remove duplicate coordinates}

\State Sort pairs $(\texttt{cols}[i],\texttt{rows}[i])$. \Comment{First sorting pass}
\State Remove duplicate pairs and update \texttt{nnz}.

\vspace{\commentspace}
\State $\triangleright$ \textbf{Step 2: build CSC for $L$ bitmaps}
\State $\texttt{idxs}[i]\gets \texttt{rows}[i] + N\times\texttt{cols}[i]/32$
\State $\texttt{mask\_l}[i]\gets 1\ll (31 - \texttt{cols}[i]\%32)$
\State Sort $(\texttt{idxs},\texttt{mask\_l})$ by keys $\texttt{idxs}$ \Comment{Second sorting pass}
\State Reduce $(\texttt{idxs},\texttt{mask\_l})$ by keys $\texttt{idxs}$ using OR operator
\State $\texttt{rows\_l}[i]\gets \texttt{idxs}[i]\% N$
\State $\texttt{set\_ptr\_l}[i]\gets 0$
\State $\texttt{atomicAdd}(\texttt{set\_ptr\_l}[\texttt{idxs}[i]/N], 1)$ \Comment{Count frequency}
\State $\texttt{set\_ptr\_l} \gets \text{Cumulative sum of } \texttt{set\_ptr\_l}$

\vspace{\commentspace}
\State $\triangleright$ \textbf{Step 3: build CSR for $U$ bitmaps}
\State $\texttt{swap\_ptrs(rows, cols)}$ \Comment{$U$ is transposed of $L$}
\State $\texttt{idxs}[i] \gets (N/32) \times \texttt{rows}[i] + \texttt{cols}[i] / 32$
\State $\texttt{mask\_u}[i] \gets 1 \ll (31 - \texttt{cols}[i] \% 32)$
\State Sort $(\texttt{idxs},\texttt{mask\_u})$ by keys \texttt{idxs} \Comment{Third sorting pass}
\State Reduce $(\texttt{idxs},\texttt{mask\_u})$ by keys $\texttt{idxs}$ using OR operator
\State $\texttt{cols\_u}[i] \gets \texttt{idxs}[i] \% (N/32)$
\State $\texttt{set\_ptr\_u} \gets \text{RLE}(\texttt{idxs} / (N/32))$ \Comment{Run-length encoding}
\State $\texttt{set\_ptr\_u} \gets \text{Cumulative sum of } \texttt{set\_ptr\_u}$

\vspace{\commentspace}
\State $\triangleright$ \textbf{Step 4: build \texttt{acc\_warps\_per\_j} and \texttt{i\_mapping}}
\State $\texttt{nnz\_long}[i]\gets popc(\texttt{mask\_u}[i])$
\State $\texttt{nnz\_long} \gets \text{Cumulative sum of } \texttt{nnz\_long}$
\State \scalebox{0.96}{$\texttt{acc\_warps\_per\_j}\gets \texttt{get\_warps}(\texttt{nnz\_ptr\_u},\texttt{nnz\_long})$}
\State $\texttt{nnr}\gets len(\texttt{set\_ptr\_u})-1$ \Comment{Num. of non-zero rows of $U$}
\State $\texttt{i\_mapping}[i]\gets binary\_search(0,\texttt{nnr},\texttt{set\_ptr\_u},i)$

\vspace{\commentspace}
\State $\triangleright$ \textbf{Step 5: build CSR for 1-bit elements in $U$}
\State $\texttt{nnz\_idxs}\gets \texttt{cols}$
\State $\texttt{nnz\_ptr\_u}[i]\gets \texttt{nnz\_long}[\texttt{set\_ptr\_u}[i]]$

\vspace{\commentspace}
\State \Return \begin{itemize}[leftmargin=10pt]
    \item \texttt{(mask\_u, cols\_u, set\_ptr\_u)}
    \item \texttt{(mask\_l, rows\_l, set\_ptr\_l)}
    \item \texttt{(nnz\_idxs, nnz\_ptr\_u)}
    \item \texttt{acc\_warps\_per\_j}, \texttt{i\_mapping}
\end{itemize}
\end{algorithmic}
\end{algorithm}

\begin{figure*}
    \centering
    \includegraphics[width=\linewidth]{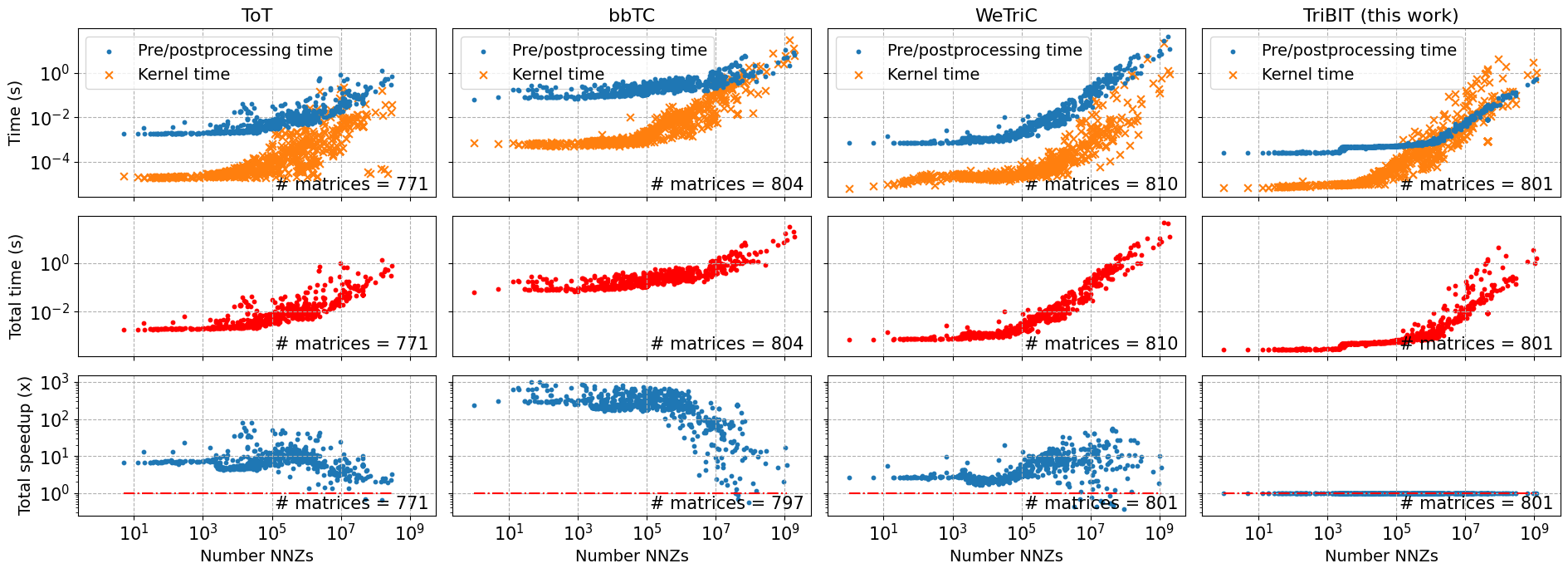}
    \vspace{-0.75cm}
    \caption{Performance comparison of ToT, bbTC, WeTriC, and \alg (this work).}
    \label{fig:performance}
    \vspace{-0.5cm}
\end{figure*}


\section{Evaluation}

\subsection{Experimental setup}

\textit{High-end Systems.} We run our single-GPU experiments on an HPC system equipped with 20 cores of an Intel Xeon Platinum 8460Y+ CPU and an NVIDIA H100 GPU (Hopper architecture). The multi-GPU executions run on a cluster of 8 nodes, each with 4 20-core  8460Y+ chips and 4 H100 GPUs.



\textit{Software Stack.} The CUDA and GPU driver versions are 12.8 and 535.86.10, respectively. For efficient GPU computations leveraging well-known operations such as cumulative sum, reduce operations, and radix sort, we use the Thrust \cite{thrust} and CUB \cite{cub} libraries (version 3.3.0). To obtain memory metrics (Section~\ref{sub:memory}), we use Nsight Systems 2024.6.2 \cite{nsight-systems}. Bitwise TCUs are called via instructions written in PTX 8.7.

\textit{Experimental Campaign.} In the single-GPU experiments, we compare \alg with ToT \cite{11153046}, bbTC \cite{yasar2020blockbasedtrianglecountingalgorithm}, and WeTriC \cite{2025-SCBV}, described in Section~\ref{sub:analysissota}. We provide data describing the execution time, memory requirements, and correctness of each technique.
In the multi-GPU experiments, we compare the scalability of \alg with that of bbTC since ToT and WeTriC do not support multi-GPU runs.


\textit{Single-GPU Workloads.} All experimental analyses are performed on 810 real-life graphs with adjacency matrices stored in \texttt{.mtx} format, and downloaded from the SuiteSparse Matrix Collection \cite{10.1145/2049662.2049663}. 
The 810 graphs are selected to cover a diverse range of sizes and domains, including social, biological, and web graphs. We also process directed graphs, which are symmetrized during preprocessing.

\textit{Multi-GPU Workloads.} We consider 11 graphs, all of them obtained from the WebGraph framework \cite{law-datasets, BoVWFI, BRSLLP}, except the Hyperlink-2012 and Hyperlink-2014 graphs \cite{Meusel2015TheGS}, which come from Web Data Commons \cite{webdatacommons-hyperlinkgraph}. These graphs are among the largest publicly available real-life graphs.


\subsection{Performance Evaluation}
\label{sec:perf}

This section compares the performance of \alg with that of the ToT \cite{11153046}, bbTC \cite{yasar2020blockbasedtrianglecountingalgorithm}, and WeTriC \cite{2025-SCBV} techniques. Figure \ref{fig:performance} contains several plots. The $x$-axis of each plot indicates the number of edges $|E|$ of the graph, specified in the metadata of the \texttt{.mtx} file. 
The $y$-axis of the first and second row of plots shows time in seconds, while the $y$-axis of the third row of plots shows speedup obtained by the \alg with respect to the other techniques including both preprocessing and kernel time. All scales are logarithmic. 

In Figure~\ref{fig:performance}, the number of matrices depicted in each subplot is indicated in its bottom-right corner. In the first and second rows of subplots, fewer matrices typically mean out-of-memory (OOM) errors. In the third row, only the intersection of matrices successfully processed by both the corresponding technique and \alg can be shown.

\begin{figure*}
    \centering
    \includegraphics[width=\linewidth]{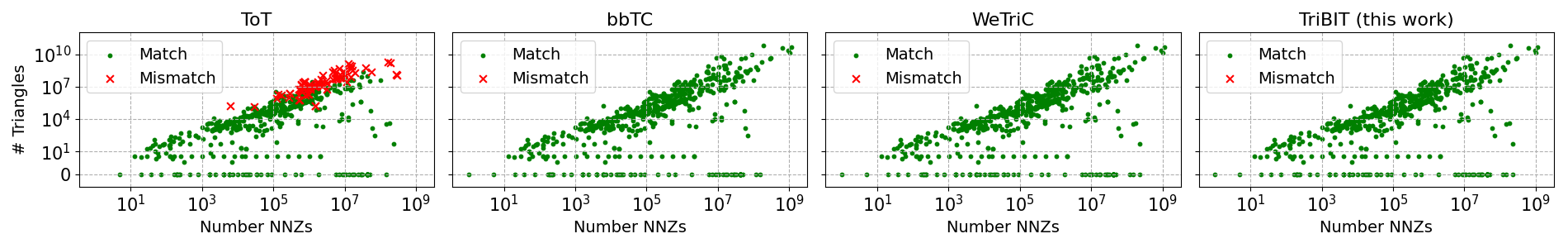}
    \vspace{-0.75cm}
    \caption{Number of triangles computed by ToT, bbTC, WeTriC, and \alg (this work).}
    \label{fig:correctness}
    \vspace{-0.25cm}
\end{figure*}

\begin{figure*}
    \centering    \includegraphics[width=\linewidth]{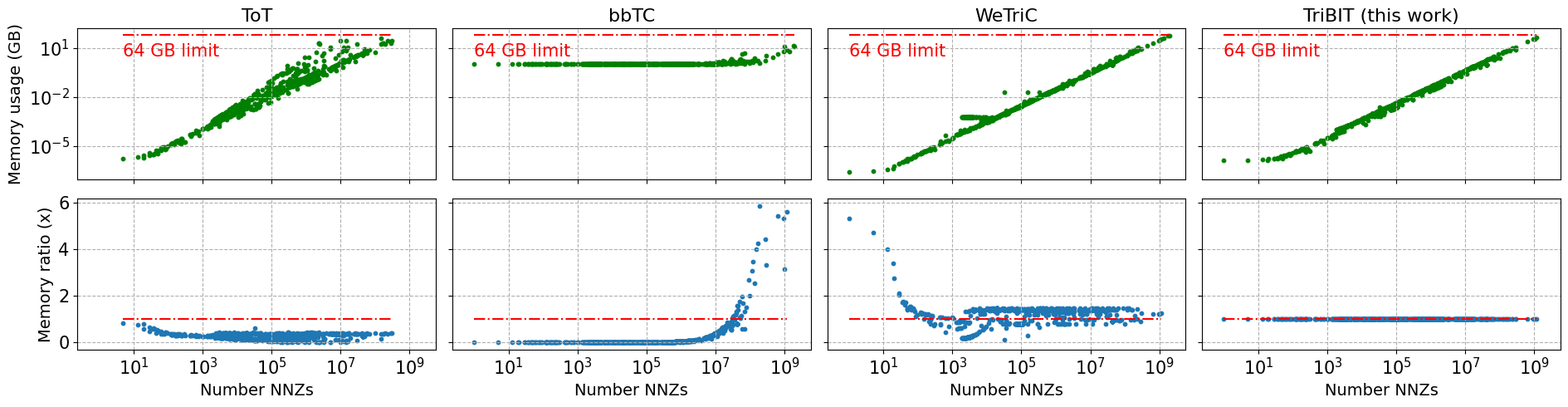}
    \vspace{-0.75cm}
    \caption{Memory consumption of ToT, bbTC, WeTriC, and \alg (this work).}
    \label{fig:memory}
    \vspace{-0.5cm}
\end{figure*}


\textbf{The first row of subplots in Figure~\ref{fig:performance}} breaks down, for the four considered approaches, the runtime across the pre/postprocessing phase and triangle counting phase. We also refer to this last phase as \textit{kernel}. 
These data demonstrate that preprocessing (and postprocessing) steps typically account for the highest workload in triangle counting, particularly for graphs with a low number of non-zero entries. In our experiments, the kernel of the ToT algorithm \cite{11153046} takes approximately $0.151$ ms on average, while its pre/postprocessing steps account for $6.735$ ms, meaning that these auxiliary steps together are roughly $44.5\times$ more expensive than the kernel itself. For bbTC \cite{yasar2020blockbasedtrianglecountingalgorithm}, the kernel averages $2.637$ ms, with preprocessing at $200.394$ ms, a factor of $76.0\times$. For WeTriC \cite{2025-SCBV}, the kernel averages $0.055$ ms and pre/postprocessing $4.428$ ms, a factor of $80.5\times$. In contrast, our \alg algorithm achieves a much more balanced distribution, with the kernel taking $0.098$ ms and preprocessing $0.755$ ms, a factor of only $7.7\times$. All reported averages are geometric means and were computed over the intersection of matrices that all algorithms successfully processed ($768$ in total) for a fairer comparison.

The kernel of \alg, described in Section~\ref{sub:parallel_kernel}, generally exhibits better performance than the kernels of prior techniques. For graphs with up to $10^4$ non-zero entries, the \alg kernel achieves very remarkable gains over the kernels of ToT, WeTriC, and specially bbTC. Beyond this threshold, the kernel of \alg performs slightly better than that of ToT (with lower variance) and WeTriC, and significantly outperforms bbTC.

Concerning the pre/postprocessing phase, ToT, bbTC, and WeTriC incur significantly lower performance than \alg. Both bbTC and WeTriC perform their respective preprocessing steps entirely on the CPU, which hinders performance considerably. 
ToT runs its entire preprocessing on the GPU, but its scheduling phase (memory allocation, sorting, tile pairing, and intersection) accounts for 91\% of the total execution time. By contrast, the preprocessing of \alg consists of simple GPU operations (see Algorithm~\ref{alg:preprocessing}) that leverage high-performance libraries (Thrust \cite{thrust} and CUB \cite{cub}), clearly improving execution time.

\textbf{The second row of subplots in Figure~\ref{fig:performance}} reports the total time, including pre/postprocessing and kernel time, required by each technique to process the graphs of our experimental setup. On average, the total time needed is $6.974$ ms, $207.628$ ms, $4.507$ ms, and $0.972$ ms for ToT, bbTC, WeTriC, and \alg, respectively. This demonstrates the superiority of \alg when considering end-to-end time.

\textbf{The third row of subplots in Figure~\ref{fig:performance}} shows the total speedup of \alg (considering both kernel and pre/postprocessing steps) with respect to ToT, bbTC, and WeTriC. For each baseline, speedups are computed only over the set of matrices that both \alg and the respective technique processed successfully. In terms of geometric mean speedup, \alg obtains $7.17\times$, $213.61\times$, and $4.63\times$ over ToT, bbTC, and WeTriC, respectively. 


\subsection{Evaluation of the Correctness of the Algorithms}
\label{sec:correctness}
This section evaluates the correctness of ToT \cite{11153046}, bbTC \cite{yasar2020blockbasedtrianglecountingalgorithm}, WeTriC \cite{2025-SCBV}, and \alg by comparing each algorithm's triangle count against a slow but exact sequential implementation of Equation~(\ref{eq:tribit_simple}). Figure~\ref{fig:correctness} shows the number of triangles counted by each approach in the $x$-axis, and the number of non-zero entries (NNZ) of the graph 
in the $y$-axis. Both axis are represented in logarithmic scale. Every data point is represented as a dot in case the corresponding approach produces the same result as the sequential algorithm, or as a cross otherwise.
Triangle counts are correct across all techniques except for ToT~\cite{11153046}, which incurs some incorrect results, particularly for large graphs. 
The ToT implementation \cite{tot_code} uses 16-bit half-precision TCU instructions that incur arithmetic precision errors.


\begin{table*}[!h]
    \footnotesize
    \centering
    \begin{tabular}{|c|c|c|c|c|c|c|c|}
        \hline
        \textbf{Dataset} & {$|V|$} & {$|E|$} & \textbf{GB} & \textbf{\# Triangles} & \textbf{Time (s)} & \textbf{GPUs} & \textbf{Triangles / s} \\
        \hline
        Hyperlink-2012 & \num{3563602789} & \num{128736914167} & 959.16 & \num{9648842110027} & \num{3126.27} & 32 & $3.09 \times 10^{9}$ \\
        eu-2015 & \num{1070557254} & \num{91792261600} & 683.91 & \num{15338196409949} & \num{51.16} & 32 & $3.00 \times 10^{11}$ \\
        Hyperlink-2014 & \num{1724573718} & \num{64422807961} & 479.99 & \num{4587563913535} & \num{435.00} & 32 & $1.05 \times 10^{10}$ \\
        uk-2014 & \num{787801471} & \num{47614527250} & 354.75 & \num{7872561225874} & \num{35.10} & 32 & $2.24 \times 10^{11}$ \\
        gsh-2015 & \num{988490691} & \num{33877399152} & 252.41 & \num{910140734636} & \num{30.23} & 32 & $3.01 \times 10^{10}$ \\
        uk-union-2006-06-2007-05 & \num{133633040} & \num{5507679822} & 41.04 & \num{453830915910} & 4.97 & 32 & $9.13 \times 10^{10}$ \\
        uk-2007-02 & \num{110123614} & \num{3944932566} & 29.39 & \num{663713224270} & 1.74 & 32 & $3.81 \times 10^{11}$ \\
        uk-2007-01 & \num{108563230} & \num{3929837236} & 29.28 & \num{668826533027} & 1.98 & 32 & $3.38 \times 10^{11}$ \\
        uk-2006-09 & \num{106288541} & \num{3871625613} & 28.85 & \num{518989781579} & 13.95 & 32 & $3.72 \times 10^{10}$ \\
        gsh-2015-host & \num{68660142} & \num{1802747600} & 13.43 & \num{520901310734} & 5.05 & 32 & $1.02 \times 10^{11}$ \\
        twitter-2010 & \num{41652230} & \num{1468365182} & 10.94 & \num{34824916864} & \num{27.42} & 32 & $1.27 \times 10^{9}$ \\
        \hline
    \end{tabular}
    \vspace{4pt}
    \caption{Graph evaluation.}
    \label{tab:multigpu}
    \vspace{-25pt}
\end{table*}

\subsection{Evaluation of the Memory Footprint}
\label{sub:memory}
This section evaluates the memory footprint of the four considered approaches.
The first row of subplots in Figure~\ref{fig:memory} shows the memory consumption of each technique. The $y$-axis represents the memory usage in terms of GB and the $x$-axis shows the number of non-zero entries (NNZ) of the graph. 
The memory consumption of the ToT, WeTriC, and \alg approaches grows linearly with the number of non-zero elements of $U$ (i.e., the number of edges in the graphs). In contrast, bbTC consistently uses 1 GB of memory for graphs with less than $10^6$ edges, and experiences an increase in terms of memory requirements for larger graphs.

The second row of subplots in Figure~\ref{fig:memory} shows 
the memory consumption ratio of each approach with respect to \alg. Values smaller than 1 indicate a higher memory footprint than \alg, while values larger than 1 indicate a smaller memory footprint.
The \alg algorithm consistently uses less memory than ToT, but up to a $1.5\times$ more than WeTriC for graphs with more than $10^3$ edges. This higher memory footprint is caused by temporary data structures used during preprocessing (Section~\ref{sec:preprocess}). For bbTC, we observe \alg requires less memory for graphs with up to approximately $10^8$ NNZ entries, after which bbTC exhibits better memory management.

\subsection{Multi-GPU Scenario Evaluation}

This section discusses our multi-GPU experiments.
Table~\ref{tab:multigpu} shows per each considered graph its vertex and edge counts, its uncompressed size in GB (i.e., raw size of the graph on host), number of triangles, execution time, number of GPUs (32 for all, split across 8 nodes of 4 GPUs each), and triangle counting throughput. 
Data in Table~\ref{tab:multigpu} demonstrate that \alg achieves remarkable performance on massively large graphs. \alg successfully processes 1 TB graphs with 3.6 billion vertices and 128.7 billion edges (Hyperlink-2012) on 32 GPUs. \alg obtains triangle counting throughput values of up to 381 billion triangles per second (uk-2007-02) on 32 GPUs. \alg processes the eu-2015 graph, of 91.8 billion edges, in only 51.16 seconds, achieving a 300 billion triangles per second throughput. Graphs such as uk-2014 (47.6 billion edges) and uk-2007-01 (3.9 billion edges), yield remarkable results at 224 billion and 338 billion triangles per second, respectively.

\begin{figure}
    \centering
    \includegraphics[width=\columnwidth]{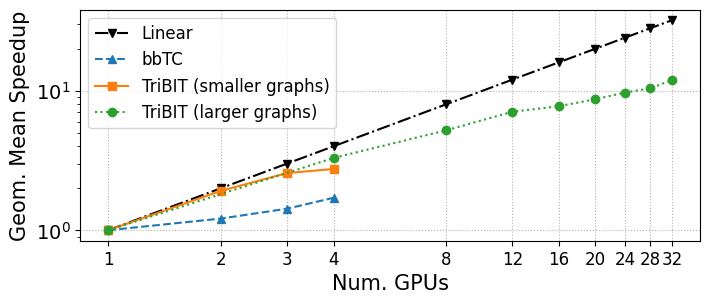}
    \vspace{-8mm}
    \caption{Scalability of the multi-GPU \alg algorithm.}
    \label{fig:scalability}
\end{figure}

Figure~\ref{fig:scalability} shows the scalability of multi-GPU \alg. 
\alg (smaller graphs) shows geometric mean speedups obtained from experiments on a single 4-GPU node across the following graphs: sk-2005 (\num{1949412601} edges), it-2004 (\num{1150725436} edges), uk-2005 (\num{936364282} edges), arabic-2005 (\num{639999458} edges), and indochina-2004 (\num{194109311} edges). Data regarding the only considered state-of-the-art approach supporting multi-GPU, bbTC, are also obtained using these graphs. Figure~\ref{fig:scalability} shows that \alg achieves better scalability than bbTC for 2, 3, and 4 GPU devices. 

\alg (larger graphs) presents geometric mean speedups over a single-GPU execution for up to 8 nodes (4 NVIDIA H100 GPUs in each, 32 GPUs in total) on all graphs mentioned in Table~\ref{tab:multigpu}, except for Hyperlink-2012, eu-2015, and Hyperlink-2014, which cannot run on a single node due to host out-of-memory (OOM) errors. 
Data on Figure~\ref{fig:scalability} demonstrate that \alg achieves remarkable parallel efficiency.





\section{Related work}


\textbf{Multi-threaded CPU approaches}~\cite{openMP} often use a vertex-parallel paradigm~\cite{7113280, yasar2020blockbasedtrianglecountingalgorithm, beamer2017gapbenchmarksuite} with degree-based ranking and optimized intersections of neighborhood lists~\cite{LATAPY2008458}. Other works introduce the \textit{cover-edge set} concept~\cite{fast_bader_2023, bader2023triangle}, identified via BFS, to avoid redundant intersections while using linear memory. Additionally, masked SpGEMM~\cite{parallel_azad_2015} has been proposed as a useful primitive for triangle counting. However, CPU-based techniques suffer from workload imbalance, making them unfeasible for GPUs.

\textbf{GPU-based approaches} utilize massive parallelism for triangle counting. Among them, edge-parallel techniques~\cite{bisson_mauro, wang2017gunrockgpugraphanalytics} are a common paradigm. One of the first scalable GPU TC algorithms \cite{Green2014FastTC} uses an intersect-path primitive based on Merge Path~\cite{gpu_green_2012}. Other approaches \cite{Bisson2017HighPE} uses bitmap-based set intersections and heuristics that choose one out of four optimized GPU kernels. TriX \cite{Hu2017TriXTC} is one of the earliest works to scale triangle counting to extreme sizes; it uses 2D graph partitioning and binary-search intersections. TriCore~\cite{8665796_2018} partitions CSR graphs across multiple GPUs, overlaps data movement using stream buffers, and relies on binary-search intersections. TRUST~\cite{Pandey_2021} proposes a vertex-centric algorithm that scales triangle counting across up to 1,024 GPUs, reaching graphs of over 42 billion edges. WeTriC~\cite{2025-SCBV} is \textit{wedge-centered} and leverages binary searches to verify the closing edge of each wedge. Lastly, ToT~\cite{11153046} is the first approach that utilizes TCUs to enhance performance. While these techniques incur heavy CPU preprocessing time (graph reordering, CSR construction, etc.), \alg relies in fast-to-generate data structures.
%

\textbf{Hybrid CPU-GPU approaches}~\cite{Mailthody2018Collaborative,yasar2020blockbasedtrianglecountingalgorithm} delegate subgraphs to either the CPU or the GPU at runtime, effectively counting triangles simultaneously on both architectures.

\section{Conclusions}

This paper introduced \alg, the first GPU algorithm for triangle counting (TC) that leverages bitwise TCUs. We presented data structures tailored to the TC problem, an efficient preprocessing phase, and a TC kernel, with algorithms for both single- and multi-GPU settings. \alg achieves substantial speedups over the state of the art on single-GPU workloads, ranging from $4.63\times$ to $213.61\times$ on average. For multi-GPU, \alg successfully processes graphs of up to 128 billion edges with a throughput of 381 billion triangles per second.

\section{Acknowledgements}
This work has received funding from ‘Future of Computing, a Barcelona
Supercomputing Center and IBM initiative’ (2023). It has been
partially supported by the project PID2023-146511NB-I00 funded by the
Spanish Ministry of Science, Innovation and Universities MCIU /AEI
/10.13039/501100011033 and EU ERDF.

\newpage
\bibliographystyle{plain}
\bibliography{references}

\end{document}